# Frequency stability transfer between lasers separated by 180 nm through an unbalanced interferometer assisted by an acousto-optic tunable filter

**MATHIAS POLVERINO[1,2,3], SACHA WELINSKI[1], VINCENT CROZATIER[1], ALIENOR ROUXEL[1,2], EDER VERA GUZMAN[1], GABRIEL BOCCARA[2], FABIENNE GOLDFARB[2], FABIEN BRETENAKER[2], PERRINE BERGER[1], LOIC MORVAN[1]**

*[1]Thales Research and Technology, 91120 Palaiseau, France*
*[2]Laboratoire Lumière, Matière et Interfaces (LuMIn), CNRS, Université Paris-Saclay, 91400 Orsay, France*
*[3]Thales Land and Air Systems, 91470 Limours, France*

**We demonstrate an optical frequency stability transfer between two lasers separated by 180 nm using an unbalanced interferometer and an acousto-optic tunable filter. The controlled laser achieved a relative stability better than $1×10^{-10}$ up to $2×10^3$ s, showcased through the phenomenon of Electromagnetically Induced Transparency. The lock enables frequency tuning over hundreds of MHz while preserving stability and low-frequency noise operation. This method requires minimal laser power and provides continuous and broadband differentiated control over the stabilized lasers, paving the way for a multi-wavelength and compact laser control architecture compatible with quantum applications.**

The frequency stabilization of several laser sources at different wavelengths is a key function of many experiments involving optically driven quantum systems, such as optical atomic clocks [1], and various quantum systems for sensing and information processing [2,3]. In addition to frequency stabilization, a controlled and continuous frequency tuning is often desirable, together with arbitrary amplitude/phase modulation [4–6].

In the visible region, the lack of laser sources with proper stability and linewidth, and of efficient modulators, makes the creation of optical waveforms difficult directly at the atomic wavelength. This issue can be addressed using sum frequency generation (SFG) [7,8], but then requires a proper stabilization between the lasers to be combined. Typical solutions combine referencing to atomic/molecular transitions with reference cavities and/or optical frequency combs. Although extremely efficient and offering metrological performance, such implementations are bulky and expensive. All-fiber ring cavities [9] address these drawbacks without loss of performance, but at the cost of a limited optical bandwidth.

On the other hand, fibered Unbalanced Mach-Zehnder Interferometers (UMZIs) offer a simple, low-cost and efficient solution to stabilize lasers with excellent performance [10]. They can be either passively [11,12] or actively [13] stabilized. When implemented with a frequency-shifted arm, usually with an acousto-optic modulator (AOM), the interference signal at the output is a beatnote which is shifted away from low-frequency electronic noise [10,12], also offering the possibility to arbitrarily and continuously tune the laser frequency [14].

Even if several works report on the stabilization of several lasers on the same fibered UMZI [15], this implementation suffers from severe limitations. First, discriminating between the different error signals becomes problematic, as the beatnote frequency is the same for all the lasers. Optical spectral filtering with several detectors circumvents this difficulty at the cost of complexity, especially for closely spaced wavelengths. Conversely, when the wavelength difference is large, the AOM becomes the limiting factor when implemented in standard fibered or free-space configurations, due to the intrinsic frequency/angle/wavelength selectivity of Bragg diffraction. In contrast, optical fibers allowing single-mode and polarization-maintaining operation over several octaves are commercially available.

We propose here to replace the standard frequency-shifting AOM configuration by an Acousto-Optic Tunable Filter (AOTF) to overcome these constraints. Indeed, an AOTF intrinsically links a specific diffracted wavelength to a specific acoustic frequency while maintaining the same diffraction angle over up to an octave with a single device, and such devices are available from the visible to the infrared. It thus allows the signals from different lasers to be distinguished with a single detector. In particular, collinear-beam AOTFs [16] exhibit high spectral resolution, enabling lasers with relatively close wavelengths to be individually handled, as well as high diffraction efficiency at lower power as compared with standard AOMs.

Here, we report on the use of a UMZI with an AOTF to demonstrate wideband stability transfer between two lasers separated by 180 nm, i.e., imposing the frequency stability of a reference laser on a laser at a different wavelength, in a Rydberg-based RF sensor experiment using rubidium vapor. This experiment illustrates particularly well the need for two lasers to be frequency locked over hour-long timescales, as required to scale up the lab experiments of RF sensors [17,18] into real-field applications.

The experimental setup is presented in Fig. 1. A 1560 nm fibered laser (NKT Koheras X15) is phase-modulated at 2.2 MHz using an electro-optical modulator (EOM) and frequency doubled in a periodically poled lithium niobate (PPLN) waveguide to generate a 780 nm beam, called the reference laser, see Fig. 1(a). A part of this beam is sent into a rubidium saturated absorption set-up, in order to stabilize the laser on the $5S_{1/2}, F = 3$ - $5P_{3/2}, F = 3$ transition of $^{85}Rb$ by servo-locking through the laser current input. The remaining 780 nm light is sent through the UMZI and another rubidium cell where the Electromagnetically Induced Transparency (EIT) measurement is performed. A small pickup of the laser power at 1560 nm (Freq. meas.) is used to measure the reference laser frequency drift with respect to other optical references, as described below. A second laser at 960 nm (external cavity diode laser NewFocus, Velocity TLB6719), called the controlled laser, is partially sent to the UMZI, and the rest is used for the EIT measurement. The UMZI is presented in Fig. 1(b). The arms are first fibered (PM780HP) and then sent into free space using reflective collimators to tackle chromatic issues. The long arm of the UMZI includes a piezoelectric fiber stretcher (Optiphase PZ3) placed inside a compact oven with active temperature control. In the short arm, an AOTF (Fastlite Dazzler HR25) is driven by two different RF frequencies $(f_1, f_2)$, each of which is used to modulate a different laser field. The diffraction in the AOTF shifts incoming laser optical frequencies by their associated RF frequency ($f_1$ or $f_2$), rotates their polarization by 90° and deflects them by the same angle. The two arms of the UMZI are recombined using a beam splitter and focused on the photodiode PD2. The collimators are carefully oriented so that the polarizations of both arms are aligned on PD2. The fiber length difference between the two arms is 15 m, which corresponds to a free-spectral range (FSR) of ~13 MHz. In each arm, the reference laser field has a power of 300 µW, and the controlled laser field a power of 100 µW. Unlike AOM-based implementations, which suffer from significant diffraction losses, the present architecture is well adapted to these modest optical powers [16]. The detected signal consists of the sum of two beatnotes at $f_1$ and $f_2$, which correspond to the interference beating of the 780 nm and 960 nm laser fields respectively. After PD2, this signal is divided into two channels and each of them is mixed with a different local oscillator frequency, $f_1$ or $f_2$, to provide two error signals corresponding to the phase difference between the arms of the UMZI for the reference and controlled wavelengths, respectively.

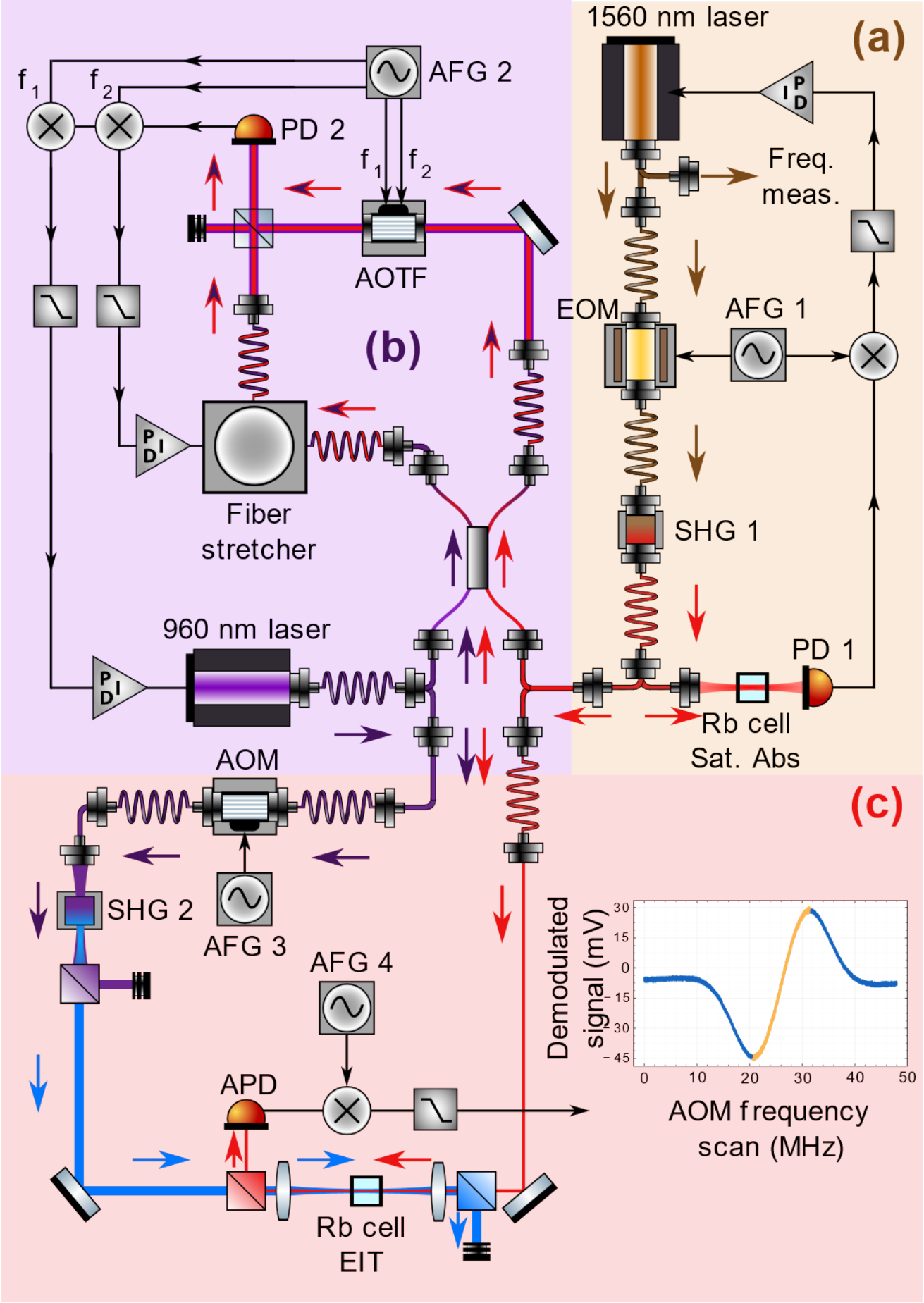

Fig. 1. Experimental setup for optical frequency stability transfer of the 780 nm reference laser, stabilized in (a), to the 960 nm controlled laser, stabilized in (b). Readout of frequency drift through the electromagnetically induced transparency demodulated signal (c).

The reference error signal is used to stabilize the UMZI through the fiber stretcher (~kHz bandwidth). The second error signal is used to lock the controlled laser frequency through the laser diode current control input. Both servo loops are implemented with a NewFocus LB1005. The AOTF temperature is stabilized at 35 °C throughout the measurements, to avoid any phase drift due to crystal temperature fluctuations in the AOTF arm.

Fig. 2 shows the downconverted beatnote amplitude of the amplified signal after PD2 when detuning the demodulation from the modulation by 1 kHz for the controlled and reference wavelengths, with respect to the applied RF frequency. As can be seen, each optical field is diffracted by a precise RF frequency: there is no cross-diffraction for the RF frequencies used here. The RF resolution is ~30 kHz, limited by the acoustic propagation time in the crystal, which corresponds to an optical resolution of ~130 GHz [19]. Therefore, several lasers separated by at least this resolution could be independently locked, enabling multiple stability transfer over the 650–1100 nm operating range of the AOTF. The maximum diffracted amplitude of 140 mV for 23 dBm RF power from Fig. 2 corresponds to a 70 % diffraction efficiency for both wavelengths.

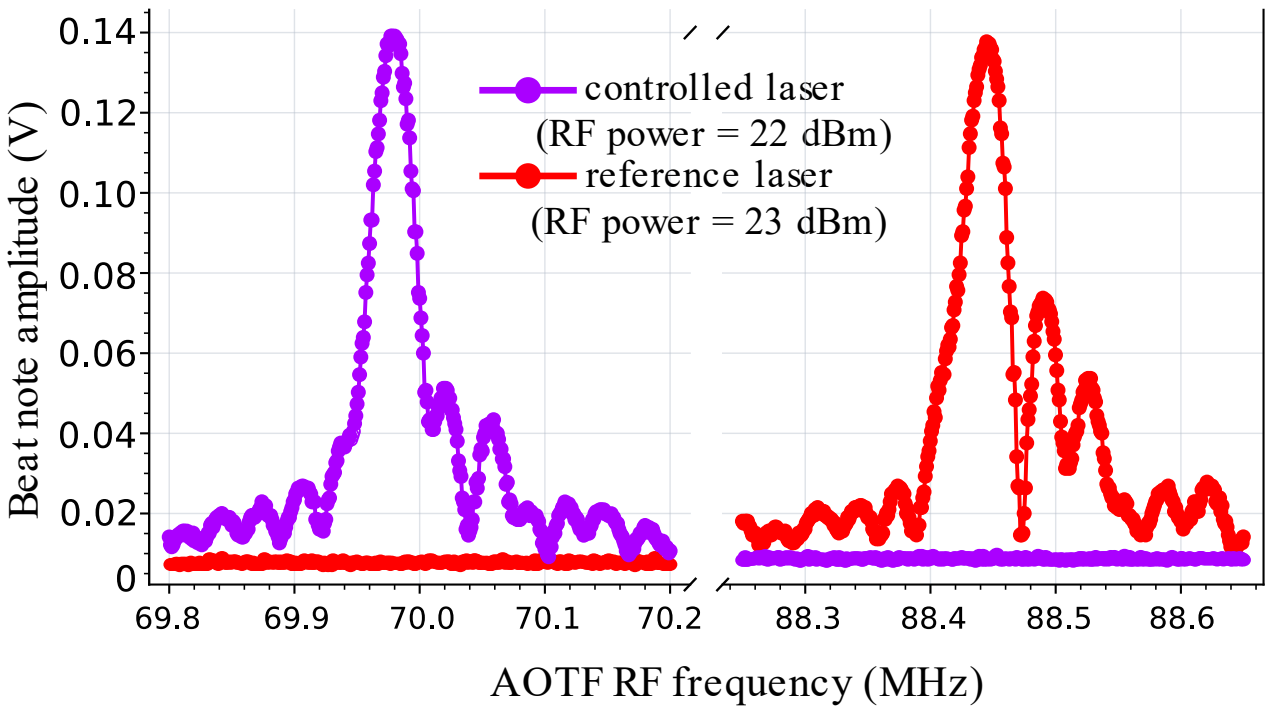

**Fig. 2.** First-order diffraction beatnote amplitude for the controlled laser (purple) and the reference laser (red), as a function of the RF frequency applied to the AOTF.

As in a standard self-heterodyne setup [20], the optical frequency noise was extracted from the beatnote at the UMZI output. Even if this measurement is limited by the Arbitrary Function Generator AFG 2 driving the AOTF, it allows us to estimate the locking bandwidth of the laser at 100 kHz. Fig. 3 shows the optical frequency noise of the controlled laser when free running (grey line) or locked (green line) on the UMZI. The orange line is the frequency noise of the AFG 2 driving the AOTF. When locked, the 960 nm laser frequency noise is reduced over a 100 kHz bandwidth, following the bottom line set by the frequency noise of the AFG 2. In this measurement, it should be noted that this noise floor is then limited by the AFG 2 frequency noise, but it is not the case anymore after demodulation.

To quantify the frequency stability transfer, the long-term frequency drifts of both the reference and the controlled lasers have been analyzed. Here, a demodulated EIT signal has been used to monitor the relative drift of the lasers as can be seen in the schematic view at the bottom of Fig. 1(c): the 960 nm light is amplified and frequency doubled in a free space PPLN crystal to obtain 480 nm light. The 780 nm and 480 nm beams are sent counter-propagating in free space and focused into a rubidium-filled commercial cell (GC19075-RB, Thorlabs). The 780 nm waist (70 µm, 16 µW power) is chosen smaller than the 480 nm one (100 µm, 140 mW power). The EIT condition appears when the 780 nm field addresses the line $5S_{1/2}, F = 3$ - $5P_{3/2}, F = 3$ of $^{85}Rb$ and the 480 nm field addresses the line $5P_{3/2}$ - $34D_{5/2}$. An AOM is used to scan the 960 nm laser field frequency before the SHG and the 780 nm transmission is detected using an avalanche photodiode (APD). The demodulated homodyne APD signal with respect to the AOM drive frequency is shown in Fig. 1(c). It exhibits a bijective zone (yellow region over 12 MHz) which can be used as a frequency discriminator to translate reference and controlled laser frequency drift into a voltage drift. If this drift is too large, the demodulated APD signal leaves the bijective zone of the EIT signal and the drift can no longer be monitored.

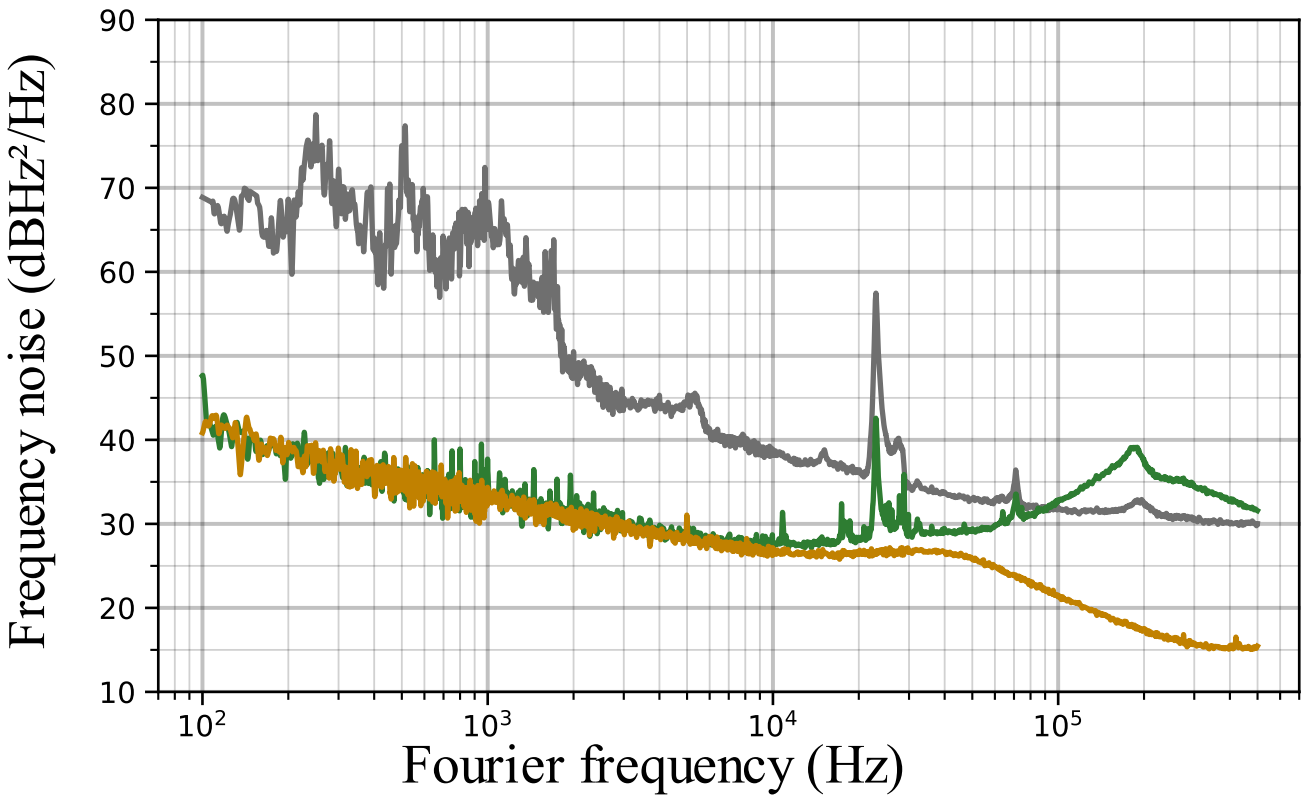

**Fig. 3.** 960 nm controlled laser frequency noise power spectral density extracted from the UMZI beatnote when the laser is locked (green) or not (grey). Orange line is AFG 2 equivalent optical frequency noise.

In parallel, the frequency drift of the reference laser is monitored via beatnotes with two independent laser sources at 1560 nm, also stabilized on a saturated absorption in a Rb cell. The Allan deviation of the reference laser is then obtained without ambiguity with the three-cornered-hat method applied to the three beatnotes.

Normalized Allan deviations for frequency drifts of the controlled and the reference lasers are shown in Fig. 4, for different locking conditions. Frequency drift of the 480 nm laser field has been calculated by subtracting the contribution of the 780 nm reference laser to the Allan deviation from the demodulated EIT signal and the frequency drift of the 960 nm laser field corresponds to half that of the 480 nm laser field. In all cases, the controlled laser is locked on the UMZI; otherwise, its frequency noise and instability prevent any EIT measurement. When the reference laser is stabilized on the saturated absorption (green curves in Fig. 4), the relative stability $\delta\nu_{960\text{ nm}}/\nu_{960\text{ nm}}$ of the controlled laser is better than $1 \times 10^{-10}$ up to $2 \times 10^{3}$ s. When unlocking the reference laser (blue curves), the frequency drift of the controlled laser follows the reference laser drift. Here the measurement stops at ~30 s, as the voltage read by the APD crosses the maximum of the demodulated EIT signal, making the direction of the frequency variation ambiguous.

In the third configuration (purple curves), the reference laser is locked but the UMZI is not: the controlled laser exhibits an important drift and does not follow the reference (after ~20 s, the APD signal leaves the EIT bijective zone). These results evidence the frequency stability transfer from the reference laser to the controlled laser when the UMZI is locked.

In addition, we show here that when the controlled laser is locked on the UMZI, it becomes possible to tune its frequency lock point by changing the AFG 2 modulation or demodulation phase. Indeed, as shown in [14], once the laser is locked, a change $\Delta\varphi$ of the phase difference between the AFG 2 modulation and demodulation signals shifts the controlled laser frequency by $\Delta\varphi/(2\pi\Delta\tau)$, where $\Delta\tau$ is the delay between the UMZI arms; a $2\pi$ phase change thus corresponds to one FSR.

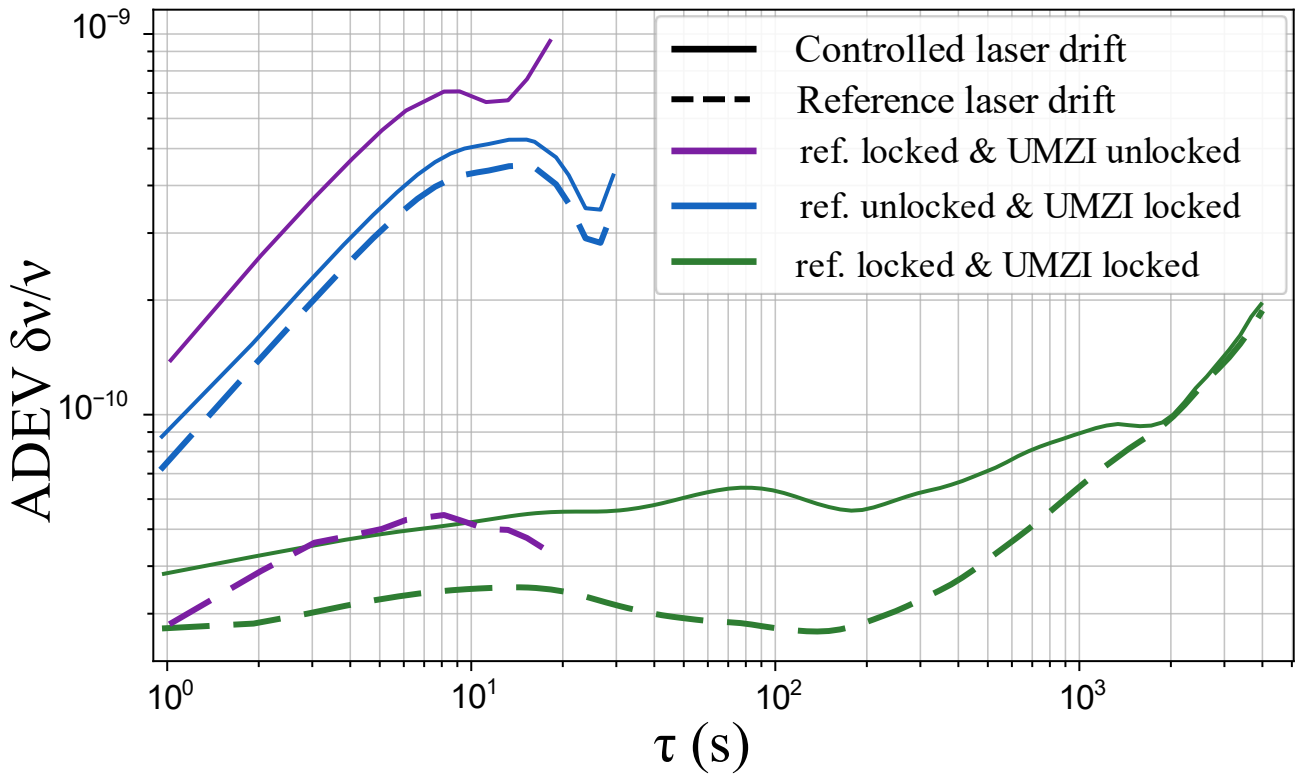

**Fig. 4.** Normalized Allan deviations for the controlled (dot, solid lines) and reference (cross, dashed lines) laser frequencies for different locking configurations: reference and UMZI locked (green), reference unlocked and UMZI locked (blue), reference locked and UMZI unlocked (purple). Controlled laser was locked for every configuration.

This method is used to scan the EIT demodulated signal without changing the AOM drive frequency, as can be seen in Fig. 5: by increasing and decreasing the phase of the AFG 2 demodulation signal used for the controlled laser, the controlled laser frequency is shifted upward and then downward as indicated by the EIT readout voltage. The overall frequency excursion, around 340 MHz in this configuration, is limited by the modulation input range of the controlled laser diode current but remains broader than the range of an AOM in double-pass configuration. Combining several actuators of the laser (diode current, temperature, cavity piezoelectric and motor) would extend this range toward the nm range.

In conclusion, we demonstrated the use of a UMZI assisted by an AOTF to transfer the optical frequency stability of a reference laser operating at 780 nm to a laser at 960 nm. A relative frequency stability better than $1\times10^{-10}$ up to $2\times10^{3}$ s has been measured at 960 nm, through EIT in a rubidium vapor cell. This value is close to the relative stability of the reference, locked on a Rb cell through saturated absorption. We also showed how the UMZI allows tuning the controlled laser frequency while locked, on a broader range than an AOM could address. Our ambition now is to increase this span to a few nanometers for Rydberg RF sensing applications. We also stress that the stability transfer device shown here can be used at any wavelength within the optical bandwidth handled by the AOTF (here 650–1100 nm) and the propagation range of the optical fiber (here PM780HP, 770–1100 nm) and can then be scaled to the 1–1.6 µm range using another AOTF (900–1700 nm) and HI1060 fibers (980–1650 nm), and therefore paves the way for efficient and compact laser stabilization transfer devices for many quantum applications requiring several lasers at different wavelengths.

**Funding.** Agence Nationale de la Recherche (ANR-24-CE42-4806, Transtab); Horizon Europe Framework Programme (101131069, AgiLight); European Defence Fund (101103417, EDF-2021-DIS-RDIS-ADEQUADE).

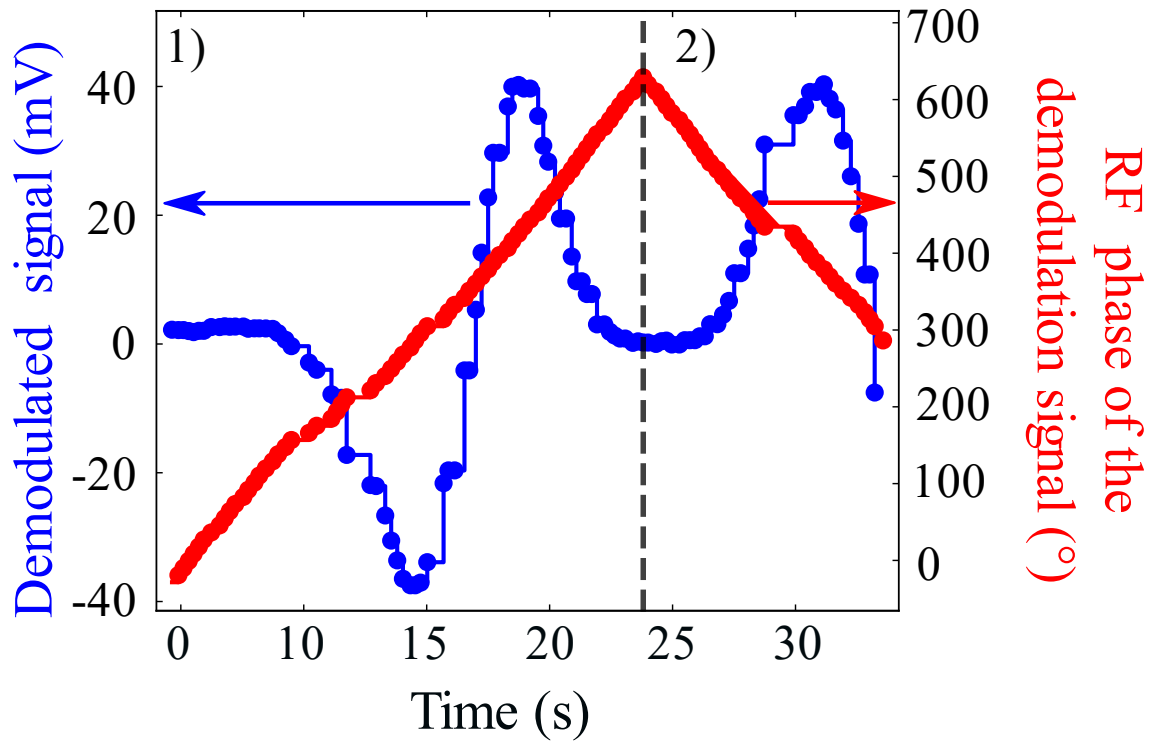

**Fig. 5.** Tuning the frequency locking point of the controlled laser through the UMZI by changing the phase inside the interferometer: 1) forward frequency sweep, 2) backward frequency sweep.

**Acknowledgment.** The authors thank M. Barré (Thales R&T) for the AOTF characterizations and H. Snijders (Thales R&T) for his help with the long-term stability measurements. This study was funded by the European Union. Views and opinions expressed are, however, those of the author(s) only and do not necessarily reflect those of the European Union or the European Commission. Neither the European Union nor the granting authority can be held responsible for them.

**Disclosures.** The authors declare no conflicts of interest.

**Data availability.** Data underlying the results presented in this paper are not publicly available at this time but may be obtained from the authors upon reasonable request.

## Full references